\documentclass[letterpaper]{article}
\usepackage[preprint]{aaai2027}
\usepackage{times}
\usepackage{helvet}
\usepackage{courier}
\usepackage[hyphens]{url}
\usepackage{graphicx}
\usepackage{natbib}
\usepackage{caption}
\usepackage{algorithm}
\usepackage{algorithmic}
\usepackage{booktabs}
\usepackage{array}
\usepackage{tabularx}
\usepackage{amsmath}
\usepackage{amssymb}
\usepackage{listings}
\usepackage{tikz}
\usetikzlibrary{arrows.meta}

\newcommand{\ppage}{\textsc{PPAGE}}

\usepackage{fancyhdr}
\fancypagestyle{aaai@preprint}{%
  \fancyhf{}%
  \fancyhead[C]{\small\itshape Under peer review at EAAI-27.}%
}

\title{\ppage{}: A Predator--Prey Gridworld as an Undergraduate On-Ramp\\
to Multi-Agent Reinforcement Learning}
\author{%
\normalfont\small
\begin{tabular}{@{}c@{\hspace{0.20in}}c@{\hspace{0.20in}}c@{}}
  \textbf{Muhammad Ahmed Atif} & \textbf{Afshad Yazdi Sidhwa} & \textbf{Areesha Kashif} \\
  School of Science and Engineering & School of Science and Engineering & School of Science and Engineering \\
  Habib University & Habib University & Habib University \\
  Karachi, Pakistan & Karachi, Pakistan & Karachi, Pakistan \\
  \texttt{\small muhammad.atif@habib.edu.pk} & \texttt{\small as08820@st.habib.edu.pk} & \texttt{\small ak10347@st.habib.edu.pk}
\end{tabular}
\\[1.1em]
\begin{tabular}{@{}c@{\hspace{0.20in}}c@{}}
  \textbf{Muhammad Affan} & \textbf{Mohammad Shahid Shaikh} \\
  School of Science and Engineering & School of Science and Engineering \\
  Habib University & Habib University \\
  Karachi, Pakistan & Karachi, Pakistan \\
  \texttt{\small ma08910@st.habib.edu.pk} & \texttt{\small shahid.shaikh@sse.habib.edu.pk}
\end{tabular}
}
\affiliations{
}

\begin{document}

\maketitle
\thispagestyle{aaai@preprint}

%
\begin{abstract}
Multi-agent reinforcement learning (MARL) is taught almost exclusively
at graduate level. Single-agent RL has a genuine undergraduate on-ramp;
however, it terminates at the multi-agent step. The reason generalizes
past MARL: tools that call themselves accessible to newcomers assume a
preparation floor they do not explicitly state, because the audience
they were built for has already achieved it. \ppage{} (Predator--Prey
Archetype Gridworld Environment) is built for the undergraduate who has
not, and tests one key claim: an enforced extension contract lowers the
preparation a contribution needs, because a contributor satisfies one
interface rather than understanding the system. It is an open-source
gridworld: a protected physics core, typed plugins, and eight example
learning baselines behind one two-method interface, spanning tabular
Q-learning to asynchronous actor--critic. A fixed seed reproduces
construction and rollouts bit-for-bit; parameter-level determinism
excludes the asynchronous baseline. This is an experience report on
supervised undergraduate research, not a controlled study. Across a
year, five undergraduate contributors rotated through and none modified
the protected core code; three of them, with no prior RL coursework,
independently implemented the same deep baseline against that interface,
producing three compliant designs with different strengths. The eighth,
a computationally distinct game-theoretic learner, needed no core
change. The evidence has limits. We observed shipped, contract-compliant
code, and one expectation we had named in advance did not hold, on a case
we found ourselves. We release the codebase, tests, and two debugging episodes
from our own failures, including an entropy collapse whose fix moved
capture rate from 25\% to 75\%.
\end{abstract}

\section{Introduction}
\label{sec:intro}

Multi-agent reinforcement learning (MARL) is taught almost exclusively at
the graduate level, and the platforms that support it assume graduate
preparation, leaving undergraduates without a route into either the
subject or research on it. The environments an instructor can reach for
sit at two extremes: research-grade platforms built for scale and
throughput, which offer genuine extension interfaces but assume
contributor fluency in deep reinforcement learning, and bespoke
single-purpose gridworlds written for one paper and abandoned once it is
published (Section~\ref{sec:related-platforms}). Neither serves a first
course, and the reason is a gap in preparation rather than in software
alone.

The multi-agent step is what reintroduces the barrier: non-stationarity,
joint action spaces, and equilibrium concepts stack on top of everything
a single-agent course already assumes, and research-scale platforms add
software-engineering weight before a student can run a first experiment.
The barrier is specific to this step rather than inherent to
reinforcement learning, since an undergraduate on-ramp for single-agent
RL demonstrably exists (Section~\ref{sec:related-onramp}). We claim that an enforced extension
contract around an immutable core lowers the preparation a contributor
needs, because it reduces what they must hold in mind from understanding
the system to satisfying one interface at a time.

\ppage{} (\textbf{P}redator--\textbf{P}rey \textbf{A}rchetype
\textbf{G}ridworld \textbf{E}nvironment) is the on-ramp this paper's
title claims: an entry point an undergraduate can reach from a first
course rather than a research workflow, and one they can contribute to
rather than only run. It is a deterministic, discrete multi-agent
pursuit--evasion gridworld whose four layers are described in
Section~\ref{sec:architecture}. This paper is an experience report on
supervised undergraduate research: it gives the context the work happened
in, the record the project left behind, and what did and did not hold,
rather than a controlled study of learning.
Section~\ref{sec:evaluation} states which of its two evidence streams
supports which claim, and Section~\ref{sec:limitations} states what
neither supports.

The system has been developed continuously since roughly mid-2025 at one
institution, staffed by undergraduate contributors who join, contribute,
and move on, five of whom are credited as software authors. Across
that period no student contributor ever modified protected core code, a finding whose evidential power we bound
in Section~\ref{sec:architecture-claims}. The most closely documented
window inside that history is a ten-week paid research program for
three undergraduates with no prior reinforcement-learning coursework.

We claim three things: that the contract lowered the preparation MARL
implementation requires far enough that contributors with no prior
reinforcement-learning coursework shipped tabular, deep, asynchronous,
and game-theoretic baselines without modifying protected core code; that
one \texttt{reset()}/\texttt{step()} contract absorbed five algorithm
classes without amendment; and that three independent DQN
implementations against it produced three compliant designs with
different strengths, none mergeable as submitted. The outcome we observe throughout is shipped,
contract-compliant code, not measured conceptual understanding.

\section{Related Work}
\label{sec:related}

\subsection{The Undergraduate On-Ramp, and Where It Stops}
\label{sec:related-onramp}

Undergraduate instruction in single-agent reinforcement learning now has
a genuine on-ramp. Introductory courses are built on minimal
prerequisites of probability, programming, and linear
algebra,\footnote{\url{https://lucasjanson.fas.harvard.edu/courses/CS_Stat_184_0.html}} and teaching infrastructure such
as EduGym~\citep{moerland2024edugym} packages canonical single-agent
environments with notebooks and exercises aimed at students rather than
benchmark throughput. \citet{atif2025bridging} build undergraduate RL
instruction around such tooling, reporting a measured learning outcome
against a control cohort.

Multi-agent reinforcement learning has no comparable on-ramp. MIT's
6.S890 is taught at graduate level and lists discrete mathematics,
algorithms, and mathematical maturity among its prerequisites,\footnote{\url{https://ocw.mit.edu/courses/6-s890-topics-in-multiagent-learning-fall-2024/pages/syllabus/}}
and 6.7950 is positioned for ``graduate or advanced undergraduate''
students;\footnote{\url{https://web.mit.edu/6.7950/www/index.html}}
comparable offerings elsewhere apply similar
cutoffs.\footnote{\url{https://www.cs.uga.edu/courses/content/csci-8920}} This is not an artifact of course
numbering but of the load the multi-agent step adds
(Section~\ref{sec:intro}). The on-ramp that exists for
single-agent RL terminates before it reaches the multi-agent case.

\subsection{Available Platforms and Libraries}
\label{sec:related-platforms}

The landscape trades \emph{accessibility}, how quickly a student can run
and reason about a first experiment, against \emph{versatility}, how much
can vary without rewriting the environment. At the versatile end,
general-purpose environments are built for research throughput:
PettingZoo~\citep{terry2021pettingzoo} standardized a Gym-like API but treats
internals as opaque, MAgent~\citep{zheng2018magent} and
SMAC~\citep{samvelyan2019starcraft} target scale rather than
interpretability, and the NetHack Learning
Environment~\citep{kuttler2020nethack} and Griddly~\citep{bamford2021griddly}
aim their configuration surfaces at researchers building novel agents. We
are not aware of any enforcing a boundary between what students may touch
and what must stay fixed; that boundary is imposed by the instructor, out
of band, every semester.

The clearest counterexample to our positioning is
OpenSpiel~\citep{lanctot2019openspiel}, which carries tabular, search, and
deep methods on one substrate and so spans the ladder more widely than
\ppage{} does. It illustrates the preparation floor rather than
dissolving it: the algorithms sit behind a C++ build surface, and the
game-theoretic framing they are organised around is itself a
prerequisite. The floor is lower here, not the ceiling higher.

Closest to \ppage{}'s own claims are training and benchmarking libraries,
which consume environments rather than provide them.
EPyMARL~\citep{papoudakis2021benchmarking} and
BenchMARL~\citep{bettini2024benchmarl} each span roughly nine algorithms
under a careful evaluation
protocol~\citep{agarwal2021deep,gorsane2022towards}, and BenchMARL calls
itself usable by people approaching MARL for the first time. That is true
and does not collide with ours, because the accessibility is measured
from a different floor (Section~\ref{sec:need}); neither has a tabular
tier, so neither lets a course begin from a table a student can print and
read. At the accessible end sit the minimal gridworlds most courses fall
back on, often variants of the classic pursuit
task~\citep{tan1993multiagent}, ideal in scope but usually a single notebook
with one observation scheme, one reward, and one algorithm.

The design applies constructionist learning~\citep{papert1980mindstorms}
and guided discovery~\citep{bruner1961act}: a first contribution is a
bounded modification against a contract the test suite already enforces,
which keeps early tasks within the working-memory bounds cognitive load
theory recommends for novices~\citep{sweller1988cognitive}. The mechanism,
students learning by contributing to a live open-source codebase, is the
one the HFOSS literature has studied for two
decades~\citep{ellis2007holistic,hislop2015multi}; we differ in that an
HFOSS placement enters a codebase whose boundaries are social, whereas
here the boundary is enforced by the architecture.

\paragraph{Software and data availability.} \ppage{} is released under
the Apache 2.0 license with no proprietary dependencies, a public issue
tracker, contribution guide, and continuous-integration configuration;
it is available at \url{https://github.com/UHUMALAB/PPAGE}, and each release is
archived on Zenodo~\citep{ppage2026software}. All results in
Section~\ref{sec:evaluation} are reproducible from the released
configuration files and a fixed seed.

\section{Statement of Need}
\label{sec:need}

A well-prepared graduate student would clear the multi-agent barrier
easily and could write a bespoke gridworld in a weekend. The gap is one
of preparation, and it is the undergraduate who is stopped by it. That
framing keeps \ppage{}'s claim distinct from its nearest neighbours':
when BenchMARL describes itself as a tool for people approaching MARL for
the first time, \emph{first time} means first time in multi-agent, and the
implied reader already has PyTorch, a research workflow, and single-agent
RL. That floor is high and never stated, because for that audience it has
already been paid. We do not claim \ppage{} is easier to extend, which
would be a claim about interface elegance rather than starting knowledge.
BenchMARL's criticism of from-scratch algorithm implementation applies to
us: it is a pedagogical asset and a research liability at once.

Three properties would lower the barrier, each available somewhere
already; what is scarce is their conjunction at a scale a single course
can hold. \textbf{Mechanistic transparency} answers the student who
cannot see what the system does, and large-scale platforms sacrifice it
by design, as do benchmarking libraries whose algorithms live inside
TorchRL loss modules. \textbf{An enforced core/extension boundary} answers
the student who cannot safely change it, since ablation questions are
trustworthy only if nothing else changed. \textbf{One substrate for every
algorithm} answers the student who cannot tell what caused what, and it
is the one both neighboring libraries structurally cannot have:
breadth \emph{across} environments is their design goal, so holding the
environment fixed while walking the algorithm axis is unavailable to them
by construction.

\subsection{The Design Conviction, and What We Watched For}
\label{sec:need-falsification}

The three properties serve a single end: the conviction the system was
built on, stated in Section~\ref{sec:intro}, that an enforced extension
contract lowers the preparation a contributor needs.

``Preparation'' can mean entry knowledge, working-set load in the sense
of \citet{sweller1988cognitive}, or how much of the codebase must be
understood before an addition runs. We built for the second and can
report only the first and the third, because nothing here instruments
cognition. Readers should treat the third as standing in for the second,
and that substitution is the main reason this is an experience report.

Three things would have told us the conviction was wrong: students
unable to produce a working baseline without maintainer intervention, a
genuine contribution that required reading or modifying the protected
core, or a new class of algorithm that forced the contract itself to
change. None of the three occurred for the extension classes the contract
was designed for: observations, rewards,
action spaces, configuration, and eight learning algorithms across five
classes. One narrower expectation did not hold, on a case documented in
the project's own README, and Section~\ref{sec:architecture-claims}
reports it. There
is a boundary to that scope, and it is a design decision rather than a
failure: external consumption was never a goal, and the two core
exposures an external adapter would need are named in
Section~\ref{sec:limitations}, with the remedy in
Section~\ref{sec:future}.
\section{System Architecture}
\label{sec:architecture}

\ppage{}'s four layers each depend only on the layer below: an immutable
\emph{core} owning grid physics and capture detection; a \emph{plugin} layer
of observation builders, reward functions and action spaces, registered
by name and reading environment state without writing it; a
\emph{configuration} layer of six YAML files plus a seed that fully
determines an experiment; and a \emph{baseline} layer of eight learning
algorithms reaching the environment only through \texttt{reset()} and
\texttt{step()}. There is no wrapper layer: everything a contributor writes
is a plugin.

\subsection{Environment Core}

The core is a bounded $n \times n$ grid of \emph{predator} and \emph{prey}
agents with randomly placed obstacles, governed by a single seeded
random-number generator with no incidental global randomness anywhere in
the codebase. All moves are applied simultaneously, so two agents can
swap positions without triggering a capture: an edge case we use to teach
that resolving actions one at a time is a modeling choice rather than a
law of nature. Episodes end by \emph{termination} at a capture threshold or
\emph{truncation} at a step limit, and every baseline keeps the two
distinct in its Bellman target; conflating them is a common student bug.
The core is not Gymnasium-compliant (Section~\ref{sec:limitations}): it
presents per-agent dictionaries under a Gymnasium-shaped surface, because
the intended reader already knows that idiom from single-agent
coursework.

\subsection{Perception, Incentive, and Action Plugins}

Five observation builders span the spectrum from a blind control through
partial, Manhattan-radius-limited perception to full world-frame and
egocentric views. Four reward functions, a base
capture/step-cost/obstacle signal and three dense shaping terms, combine
through one unconditional pipeline. The shaping terms are raw state-based
penalties rather than potential differences: predator reward decreases
linearly in the Manhattan distance to the nearest prey, and prey reward
increases in it. They therefore lack the policy-invariance guarantee
potential-based shaping provides~\citep{ng1999policy,devlin2012dynamic},
which is precisely why capture rate and cumulative reward dissociate in
Section~\ref{sec:pedagogy}; Section~\ref{sec:future} lists the recast. Three action spaces let students study how movement geometry alone
changes learned behavior.
Every category is an abstract base class with a documented read-only
contract, and a contract test calls each registered plugin twice and
asserts that agent positions are byte-identical before and after. Switching among the shipped
plugins is a one-line YAML change, and adding a new one is a
single registration line in Python, after which it too is selected from
YAML. So ``compare \texttt{local\_only} against \texttt{local\_radius}, holding
everything else fixed'' becomes available as homework rather than a
coding project. We ran that ablation ourselves
(Section~\ref{sec:eval-ablation}); it has not been set for a class.

Per-agent embodiment is delivered by the \texttt{speed\_discrete\_5}
action-space plugin, with speed encoded in the action, and it became a
plugin only after a detour. It was first written as a decorator wrapping
the environment, which worked but sat outside the plugin contract,
reachable only by composing around the environment rather than
registering against it; it was later re-implemented as a conforming
action-space plugin reaching the same behavior through the interface.
That is the one episode in which the boundary demonstrably redirected a
contribution, and it enabled the student-authored embodiment study of
Section~\ref{sec:discussion}. A full experiment is six YAML files plus a seed, launched with one
command.

\subsection{Baseline Learning Algorithms}
\label{sec:baselines}

Eight example baselines are registered under one factory and consume the
same interface. The
tabular family of IQL, CQL, and a per-team \emph{MixedTrainer} assigning
different algorithms to predators and prey lets students meet the
credit-assignment and non-stationarity problems of
MARL~\citep{tan1993multiagent,claus1998dynamics,busoniu2008comprehensive,hernandez2017survey}
on top of tabular Q-learning~\citep{watkins1992qlearning} with no neural
machinery. Deep Q-Networks~\citep{mnih2015human}, with optional
Double~\citep{vanhasselt2016double} and Dueling~\citep{wang2016dueling}
variants, then generalize across states, and three actor--critic variants
build from the textbook algorithm~\citep{sutton2018reinforcement} through
$n$-step A2C to Hogwild-parallel A3C~\citep{mnih2016asynchronous}, reusing
the same network module.
The eighth, JAL-GT, selects a correlated
equilibrium~\citep{aumann1974subjectivity,greenwald2003correlated} over a
per-state stage game by linear programming rather than updating Q-values
or a policy; it is a different computational shape from the other seven
and was built against the existing contract with no change to the
protected core, which tests the interface's reach more sharply than
another variant would. CTDE
methods~\citep{lowe2017multiagent,rashid2018qmix,sunehag2018value} are
not implemented, for bounded scope rather than principled decline.

\subsection{Four Decisions, and How They Held}
\label{sec:architecture-claims}

Each decision is stated with what we watched for and what happened.
Immutability would have shown itself broken if a contributor modified
protected code; none did. The \texttt{reset()}/\texttt{step()} contract would have
shown itself insufficient if a learner needed a new method or signature;
the same two carried all eight baselines across five algorithm classes. Typed registration makes a first contribution
\emph{bounded}, though purity is behaviorally tested rather than
structurally enforced, because \texttt{step} hands the reward function the
whole environment object. The configuration layer is where a decision did
not hold: per-team action-space assignment is not expressible in
configuration, because the core holds a single global action space, so it
happens in the generator script instead.

The boundary record needs care. A continuous-integration job
(\texttt{core-guard}) failing any diff touching \texttt{core/} arrived only in
mid-2026, after the early contributors had finished, and of its sixteen
firings seven caught the maintainer, nine were false positives and none
caught a student. We therefore make no claim that continuous integration
taught the boundary; a documented convention held before any enforcement
existed and continued to hold after. Nor do
we rest the mechanism on the zero-violation count alone: the direction
contributors were given scoped their work to the extension layer, so a
clean record is consistent with a boundary that does nothing. What carries weight is instead the embodiment episode
above, because there a contributor's first design sat outside the
contract and the architecture pulled it back in: the one case where the
arrangement could visibly have failed and did not.

\subsection{The Test: Three Independent DQN Implementations}
\label{sec:three-dqn}

The sharpest evidence is something we did not plan.
Three contributors, the same three who arrived with no prior
reinforcement-learning coursework (Section~\ref{sec:pedagogy}), each
implemented a deep Q-network against the same contract on separate
branches, in parallel. All three were compliant and none modified
protected code, yet the designs differed substantially, down to the choice
of deep-learning framework: one shipped a generic encoder contract
spanning all five observation plugins, one a bespoke encoder robust
across agent counts, one a second framework with a NumPy ring-buffer
replay. Each was strongest in a different place and the shipped baseline was
synthesized from all three: the contract constrained the boundary without
dictating the implementation behind it.

It also bounds the claim, because \emph{a narrow interface lowers merge
cost and not curation cost}. Contributors opened 30 of the 45 non-bot pull
requests while authoring 47 of 325 commits, and 12{,}459 of the 20{,}841
lines they submitted survived into the merged codebase. Formal review was
nearly absent, three reviews with no inline comments across all 53 pull
requests, but review itself was
not: it moved to the issue tracker, where contributors filed issues
against one another's pull requests and closed them as author or third
party. Twelve such threads are the visible record, and learning that
workflow was itself an outcome.
\section{Pedagogical Design and Use}
\label{sec:pedagogy}

The ten-week program named in Section~\ref{sec:intro} was five weeks of
assigned reading and theory then five of concentrated contribution; we
report that schedule as the instructor's account of the design rather
than a measured span, since the repository records only the contribution
phase.
The setting is a supervised research program, not a deployed course.
\ppage{} has not been taught to a class and no syllabus has been built
around it, so the exercises described below were designed against the
architecture rather than assigned, submitted, and graded.

\subsection{The Prerequisite Floor}

The program's arc mirrors the baseline ladder: reading, then tabular
IQL/CQL/MixedTrainer with reward and observation ablations, then
independent DQN, then actor--critic methods, then an open-ended research
question. Supervision was general direction rather than step-by-step
assignment; students implemented, debugged and tested on their own and
filed and resolved issues against one another's pull requests.

The students entered with no prior reinforcement-learning coursework: two
rising seniors who had completed the department's undergraduate AI
course, one of them a deep-learning course as well, and a rising junior
who had taken neither. That is less preparation than the cohort of 26
for whom \citet{atif2025bridging} report a measured single-agent learning
gain, and it is the reference point against which the multi-agent step
should be read. The most concrete artifact of that
floor is in the repository rather than in testimony: early on a
contributor opened an issue asking what a unit test for model training
even looks like, and merged working tests four days later. That question
is unaskable in a research-library context, which assumes the answer.

The documentation is partitioned as a mechanism rather than a courtesy: a
curated student subset of concept pages and task guides is separated from
a maintainer-only superset of decision records and bug audits, the
boundary of Section~\ref{sec:architecture} applied to prose. Contributors
implemented every baseline against the shared interface, and
Table~\ref{tab:benchmark} reports the result as a threshold: each trained
to completion, though for the tabular rows we cannot separate the outcome
from chance (Section~\ref{sec:eval-benchmark}). We report capture rate
rather than raw reward because the two dissociate under a shaped reward,
where more frequent captures can still show a lower average reward once
the per-step distance penalty over timed-out episodes dominates.

\subsection{Documented Debugging Failures}

Two failures are documented in full, with the instrumentation and the
experiments that ruled out wrong hypotheses, and assigned as reading
before a student modifies the corresponding baseline.

The first was a reward double-count. An earlier version applied its base
capture/step-cost reward inside \texttt{step()} \emph{and} let a reward plugin
add the same signal again, silently doubling the effective step cost
whenever both paths were active. The fix gave the base reward one
application path, and a regression test now checks that toggling its flag
changes only that component. We use this bug rather than a synthetic
example to teach that a value observed reaching zero is not evidence that
no logic ran twice.

\paragraph{Entropy collapse in on-policy actor--critic training.}
\label{sec:episode-entropy}
Every step ran on one diagnostic configuration, the 1v1
speed-asymmetric setup at 2{,}000 episodes, chosen because a converged
DQN result already existed to compare against. The initial symptom was a
false convergence signature: with no entropy bonus, the one-step
actor--critic's capture rate fell across successive quarters of training
from 6.4\% to 0.6\%, while the critic's loss dropped smoothly from 20.4
to 0.33. That curve reads as convergence in isolation; paired with the
falling capture rate it is a policy that has stopped attempting anything,
leaving the critic to predict a low-variance outcome. The standard
entropy bonus ($0.01$) raised the plateau to roughly 35\%, but
per-update logging showed predator entropy still collapsing to near zero
within tens of updates: the bonus masked the symptom, not the cause.

Two plausible fixes failed first: gradient clipping had almost no effect,
because Adam rescales each step by its own gradient statistics
regardless of the pre-clip magnitude, and normalizing the raw TD-error
made the collapse \emph{faster}. The isolating experiment was a critic-only
control with the actor's gradient forced to zero. Entropy still
collapsed, and the shared trunk's feature norm grew from order~3 to over
1{,}000 while the frozen policy head never moved: nothing bounded the
trunk's scale, so the critic's training inflated it and saturated the
softmax. The shipped fix is a PopArt-style
running normalizer~\citep{vanhasselt2016popart} on the critic's
regression \emph{target} rather than on the reward, rescaling the value
head analytically so already-learned predictions survive a shift in
scale. Entropy then held in a healthy 1.1--1.3 range and mean capture
rate rose from 25.1\% to 75.1\%. We assign this failure because a
smoothly decreasing loss curve is not by itself evidence of learning.

\section{Evaluation}
\label{sec:evaluation}

The paper draws on two kinds of data, and most of the ways an argument of
this shape fails come from letting one answer the other's question. The
repository stream supports the claims that the boundary held and that
contributors shipped compliant code without core access; it supports no
claim about what anyone learned, since a typed interface can be satisfied
by pattern-matching an existing plugin. The benchmark stream shows the
testbed is a valid instrument and says nothing about people.

\subsection{Software Quality and Determinism}
\label{sec:eval-software}

At commit \texttt{c26a230} (2026-08-13) the test suite reports 477 passing
tests against 446 test function definitions, dated because the count is a
moving target; no line-coverage figure was ever recorded. Continuous
integration runs the suite against Python 3.10--3.12 and the
core-protection check on every pull request, passing 23 times at each
version with zero failures. A third, advisory style-linter job gated
nothing.

The reproducibility guarantee is two separate claims. \emph{Environment
determinism}, that a fixed seed and configuration yield a byte-identical
constructed environment and an identical rollout trajectory, holds for
every baseline, A3C included, and is verified by
\texttt{tests/test\_determinism.py}. \emph{Training determinism}, that a
fixed seed additionally yields identical learned parameters, holds for
every baseline \emph{except} A3C, whose workers apply gradients to a
shared network without a lock, so the order in which they touch the
parameters depends on operating-system scheduling rather than the seed.
Identical trained weights are unattainable by construction rather than
merely unverified, so we name the exclusion rather than assert
determinism our own baseline contradicts. Reproducibility in the
benchmarking sense is addressed
elsewhere~\citep{bettini2024benchmarl}; we claim the narrower property.
\label{sec:eval-determinism}

\subsection{Multi-Seed Characterisation and Observability Ablation}
\label{sec:eval-benchmark}

Table~\ref{tab:benchmark} reports every baseline under one fixed
configuration across six environment seeds
$\{42, 101, 202, 303, 404, 505\}$, by greedy capture rate over 200
episodes. Tabular baselines trained for 30{,}000 episodes and deep
baselines for 2{,}000, so this is a common environment configuration but
\emph{not} a common training budget: an instrument property, not a ranking.
The three tabular Q-methods coincide to the decimal because on a 1v1
configuration a \emph{per-team} joint-action learner reduces to independent
Q-learning, a one-agent team's joint action space being just its five
individual actions.
JAL-GT does not, because its stage game is across teams, and a paired
comparison on the same six layouts gives it an average edge of $+1.76$
percentage points over CQL. A3C's wider spread is the seed treatment
detecting real algorithmic variance. We stop short of calling the tabular
figures evidence of \emph{learning}: the table carries no random-policy
floor, so for rows near 13\% we report consistent behavior across seeds
but not distance above chance.

\begin{table}[t]
\centering

\small
\begin{tabular}{@{}llr@{}}
\toprule
\textbf{Baseline} & \textbf{Kind} & \textbf{Capture (\%)} \\
\midrule
IQL          & tabular                 & $13.0 \pm 0.5$ \\
CQL          & tabular                 & $13.0 \pm 0.5$ \\
MixedTrainer & tabular                 & $13.0 \pm 0.5$ \\
JAL-GT       & tabular, game-theoretic & $14.7 \pm 0.8$ \\
DQN          & deep, off-policy        & $28.3 \pm 8.1$ \\
A2C          & deep, on-policy         & $41.8 \pm 13.6$ \\
ActorCritic  & deep, on-policy         & $44.1 \pm 13.3$ \\
A3C\textsuperscript{$\dagger$} & deep, async & $\approx 55$ \\
\bottomrule
\end{tabular}

\vspace{2pt}
{\footnotesize $^{\dagger}$ A3C's lock-free updates make its training
non-reproducible; the figure is the mean of twelve runs spanning
18--77\%, not a mean~$\pm$~SD over six seeds.}
\caption{Example baselines on one fixed 1v1 configuration; greedy
capture rate over 200 episodes, mean $\pm$ SD over six seeds. Not a
leaderboard: every baseline trained to completion, though the rows near
13\% are not separable from chance.}
\label{tab:benchmark}
\end{table}

The benchmark varies the algorithm and holds perception fixed; the
observability ablation does the inverse, and it is the one that tests the
architecture rather than the algorithms. Holding the DQN configuration
fixed and changing only the observation plugin, capture rate is 9.2\% for
\texttt{local\_only} (the blind control), 8.3\% for \texttt{default}, 23.9\% for
\texttt{local\_radius} at radius~2, and 28.3\% at radius~10. We draw the
radius effect and only that: directional relative-position information
roughly triples capture rate against the blind control, a gap of about 19
points against DQN's seed spread of $\pm 8.1$. These are single-seed
point estimates, so we do not read the 0.9-point difference between
\texttt{default} and \texttt{local\_only} as non-monotonicity. Because the only
change is one line of observation configuration, this is direct evidence
that the plugin boundary exposes perception as an independently
manipulable variable.
\label{sec:eval-ablation}
\section{Discussion: Positioning and Continuity}
\label{sec:discussion}

\begin{figure}[t]
\centering
\begin{tikzpicture}[scale=0.82, every node/.style={font=\footnotesize}]
  \fill[gray!15, rounded corners=2pt] (0.15,3.15) rectangle (2.75,4.95);
  \node[align=center, text=black!55, font=\scriptsize\itshape]
    at (1.45,4.62) {sparsely\\occupied};

  \draw[-{Latex[length=2mm]}] (0,0) -- (6.4,0);
  \draw[-{Latex[length=2mm]}] (0,0) -- (0,5.6);

  \node[align=center, font=\scriptsize] at (0.35,-0.38)
    {satisfy one\\interface};
  \node[align=center, font=\scriptsize] at (5.9,-0.38)
    {understand the\\codebase};
  \node[align=center, font=\scriptsize, rotate=90] at (-0.38,0.55)
    {tabular\\only};
  \node[align=center, font=\scriptsize, rotate=90] at (-0.38,5.0)
    {tabular through\\async actor--critic};

  \node[align=center] at (3.2,-1.2) {\bfseries Preparation required to extend};
  \node[align=center, rotate=90] at (-1.2,2.8)
    {\bfseries Span of the algorithmic ladder};

  \node[circle,fill=black,inner sep=1.4pt] (os) at (4.25,4.75) {};
  \node[anchor=north, font=\scriptsize] at (4.25,4.57) {OpenSpiel};

  \node[circle,fill=black,inner sep=1.4pt] (bm) at (5.5,3.6) {};
  \node[anchor=north, font=\scriptsize] at (5.5,3.42) {BenchMARL};

  \node[circle,fill=black,inner sep=1.4pt] (ep) at (4.9,3.0) {};
  \node[anchor=north, font=\scriptsize] at (4.9,2.82) {EPyMARL};

  \node[circle,fill=black,inner sep=1.4pt] (pz) at (5.0,1.7) {};
  \node[align=left, anchor=west, font=\scriptsize] at (5.15,1.7)
    {PettingZoo,\\MAgent, SMAC,\\NLE};

  \node[circle,fill=black,inner sep=1.4pt] (nb) at (0.75,0.7) {};
  \node[align=left, anchor=west, font=\scriptsize] at (0.9,0.7)
    {bespoke notebook\\gridworlds};

  \node[circle,fill=black,inner sep=1.7pt] (pp) at (1.45,4.05) {};
  \node[anchor=north, font=\scriptsize\bfseries] at (1.45,3.85)
    {\textsc{PPAGE}};
\end{tikzpicture}
\caption{Qualitative positioning of \ppage{} against representative
comparators. Both axes are ordinal and argued, not benchmarked; the
vertical axis is span rather than count, defended in the text. The claim
is the region, not any point in it.}
\label{fig:spectrum}
\end{figure}
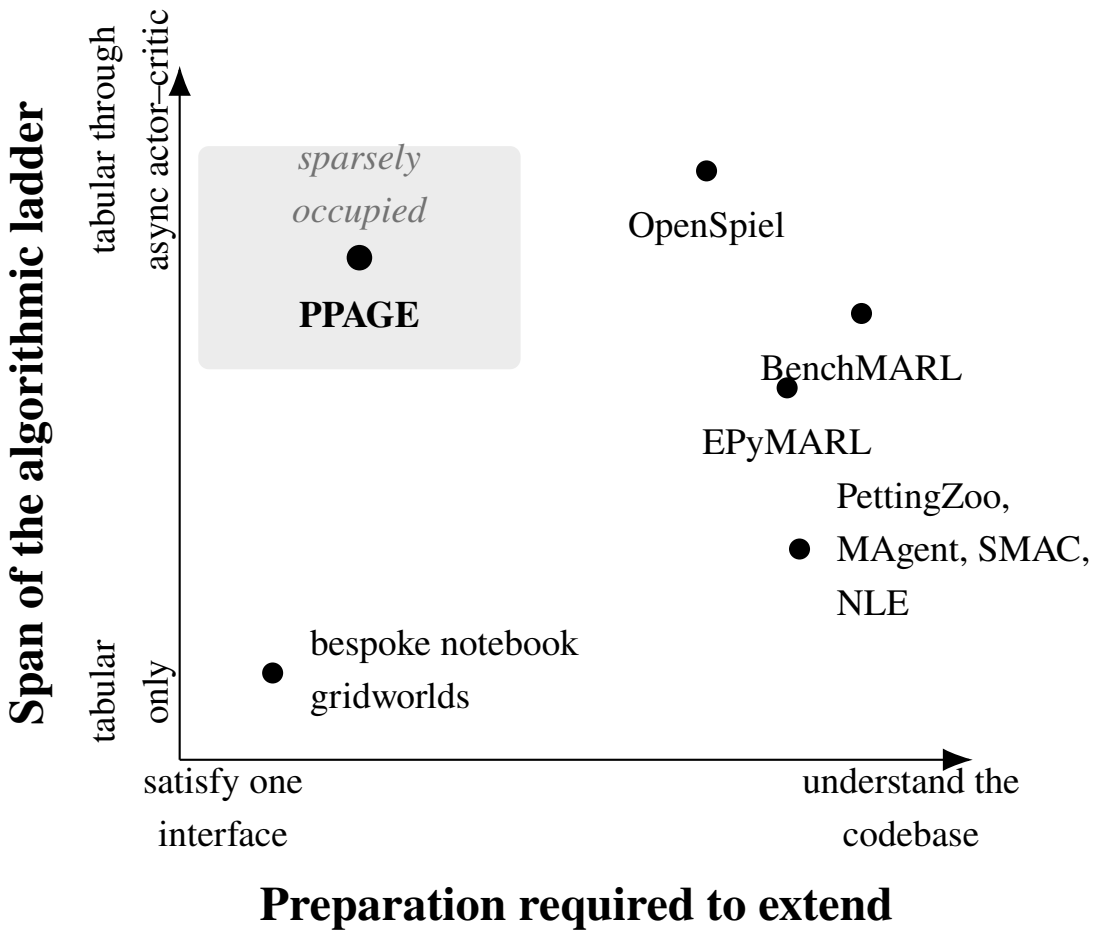

We do not claim uniqueness. We claim that the region of the design space
\ppage{} occupies is sparsely populated, and that we built it to occupy
that region. Figure~\ref{fig:spectrum} places it against its
comparators.

The horizontal axis is the preparation required to extend: what a
contributor must understand before an addition of theirs will run,
measured from their assumed starting knowledge rather than from the
interface's elegance. The vertical axis is \emph{span}, not count and not
sophistication, and that distinction is load-bearing enough to defend
rather than assume. Measured by algorithm count BenchMARL exceeds
\ppage{}, and honestly plotted it would sit above us. Measured by span it
does not, because neither it nor EPyMARL has a tabular tier, so a course
cannot begin on either from a table a student can print and read. The
test of whether the axis is gerrymandered is whether it would still be
the right one if \ppage{} did not exist, and for a paper about teaching
progression it is: what matters is whether a learner can walk the ladder
without the substrate changing underneath them. Count is the right axis
for a benchmarking paper and the wrong one here, and we make no claim of
algorithmic breadth anywhere in this paper.

The interface buys less than it might appear to. It makes a contribution
safe to \emph{accept} without risking the protected core, but it does
not make contributions that arrive in parallel cheap to
\emph{reconcile} (Section~\ref{sec:three-dqn}).

Why the region has stayed sparse is worth stating, because the answer is
not that nobody thought to occupy it. A loop holds it open: without an
undergraduate-suited MARL curriculum there is no
demand signal for an undergraduate-suited tool, and without the tool the
curriculum stays impractical to offer, which keeps the expected entrant
graduate-level. Section~\ref{sec:related-onramp} shows the loop in the
syllabi and Section~\ref{sec:need} shows it in the tooling. Absence on
one side reinforces absence on the other, and we built
\ppage{} to break the loop from the tool side.

\subsection{Continuity Under Turnover}
\label{sec:disc-turnover}

The project is one continuous effort running for just over a year.
Across 325 commits and 53 pull requests, of which
students authored 47 commits, no student contributor ever modified
protected core code, before any automated check existed or after.

The strongest claim is what held across the handoff. The earliest
contributors established the environment core and the first two
baselines, independent and centralized Q-learning, which with the
speed-aware action space are the substrate for a subsequent study of
embodiment-constrained coordination~\citep{atif2026embodiment}, reporting
that centralized learning is not universally superior once embodiment
constraints are introduced. That result is what the \emph{MixedTrainer}
baseline exists to support, closing a loop from an assigned exercise to a
released feature; it is one instance and we label it as one. Later
contributors, non-overlapping with the first, added the plugin system and
the remaining baselines without modifying the core they inherited. That
is a handoff rather than a replication, and surviving it with no stable
team ever holding the boundary is a harder test than surviving one
attentive group.

It also makes the builders the right population to test the claim
against: a tool tried only by researchers who already cleared the barrier
cannot show whether it falls. The record, not the testimony, is the
evidence.

\section{Limitations}
\label{sec:limitations}

Each scope limit traces to a documented core assumption, so the scope was
chosen rather than stumbled into: two archetypes fixed at
construction, no per-agent mutable channel beyond position, which
excludes signalling and trade, and reward plugins that read state and
never actions, which blocks action-conditioned shaping. That is a boundary, not a stage of completion.

The interface is a second boundary: nothing in the Gymnasium ecosystem
can consume the environment as it stands, and interoperability with an
external training library would require two exposures, per-agent
termination flags and declared observation specs, remedied as Section~\ref{sec:future} describes.

The evidence has sharper limits than the artifact does. There is no
pre/post concept assessment and no control cohort, a weaker instrument
than \citet{atif2025bridging} bring to the single-agent case. The five
credited are a survivor count, and we do not report how many began. All
come from one undergraduate program, and adoption cost elsewhere is
untested. The multi-seed characterization does not license cross-family
comparison (Section~\ref{sec:eval-benchmark}).

Finally, the contributors are identifiable undergraduates whose public
repository activity constitutes the evidence. All reviewed this report before submission, participation in
the research program was compensated,
and no data beyond the public record of their contributions is used.
Because the population is small and identifiable, we report aggregate
figures and named episodes rather than per-student comparisons.
\section{Future Work}
\label{sec:future}

Every item here is reachable by the mechanism the paper describes,
contributors arriving over time and building against a boundary that does
not move. Multi-agent policy gradients, opponent
modeling~\citep{albrecht2018autonomous}, regret
matching~\citep{hart2000simple}, and CTDE methods each arrive as plugins
against the existing contract, as JAL-GT already did. Exposing \ppage{} as
a PettingZoo \texttt{ParallelEnv} needs only the two core exposures named in
Section~\ref{sec:limitations}, which would turn a stated scope boundary
into a resolved one, and recasting the distance-shaping terms in
potential-based form would restore the policy-invariance guarantee they
currently lack. The measurement study is the one that matters most: a
survey and assessment across undergraduate years would convert
``outcomes are argued'' into evidence. Curation, being a human cost, is
answered by succession rather than automation, and one turn of that wheel
exists.

\paragraph{Broader impact.} \ppage{}'s documentation is static Markdown
that can be mirrored without special tooling, which matters for
instructors whose institutions cannot host or license a platform. We make
no claim about compute requirements, and we are not aware of a dual-use
concern specific to a small discrete pursuit gridworld.

\section{Conclusion}
\label{sec:conclusion}

We presented \ppage{}, a predator--prey gridworld built to serve as an
undergraduate on-ramp to multi-agent reinforcement learning: an entry
point that lowers the preparation a contributor needs rather than the
difficulty of the subject. A typed extension contract carries that
reduction, an immutable core keeps the experiments interpretable, and the
boundary held across roughly a year of turnover, before any automated
check arrived and after. Eight example
baselines span tabular Q-learning to asynchronous actor--critic behind one
unchanged two-method interface, so a single course moves across that
range without changing environments, and our own debugging failures
become teaching material.

We said at the outset what would tell us the design was wrong, and we
report the one thing that did not hold, on a case we found ourselves
rather than one raised in review. The durable result is that successive undergraduate contributors,
arriving and leaving across roughly a year, reached working multi-agent
baselines against a fixed contract without ever crossing into the code it
protects. We release the
codebase, its test suite, and its teaching materials.
\section*{Acknowledgments}
We thank Musab Kasbati (\texttt{\small musab16000@gmail.com}) and Nehal Naeem Haji
(\texttt{\small nehalnaeem13@gmail.com}) for their contributions
to the codebase, and all the undergraduate contributors whose work is
described here. This work was supported by Habib University under the Summer
Tehqiq Research Program 2026 grant, which funded the paid research
program described in Section~\ref{sec:pedagogy}.   

\paragraph{AI disclosure.} AI tools were used for editing and
formatting assistance.

\bibliography{main}

\end{document}